\documentclass[journal]{IEEEtran}
\usepackage{amsmath,amsfonts}
\usepackage{algorithmic}
\usepackage{array}
\usepackage[caption=false,font=normalsize,labelfont=sf,textfont=sf]{subfig}
\usepackage{textcomp}
\usepackage{stfloats}
\usepackage{url}
\usepackage{verbatim}
\usepackage{graphicx}
\usepackage{cite}
\usepackage{xspace}
\usepackage{xstring}
\usepackage[linesnumbered,ruled,vlined]{algorithm2e}
\usepackage{multirow}
\usepackage{booktabs}
\usepackage{makecell}
\usepackage{orcidlink}
\usepackage{hyperref}
\hypersetup{
	colorlinks=true,
	citecolor=blue,
	linkcolor=blue,
	urlcolor=blue
}

\newtheorem{example}{Example}

\newcommand{\sys}{\mbox{KernelSleuth}\xspace}
\newcommand{\PP}[1]{
	\noindent{\bf \IfEndWith{#1}{.}{#1}{#1.}}
}
\newcommand{\figcaption}{%
	\setlength{\abovecaptionskip}{4pt}
	\caption}

\begin{document}

\title{A Typestate-Guided Agent with Multi-Dimensional Kernel Knowledge for 
Cost-Effective Bug Detection}

\author{Tuo Li\,\orcidlink{0000-0002-2955-6788} and Shi-Min 
Hu\,\orcidlink{0000-0001-7507-6542},~\IEEEmembership{Fellow,~IEEE}
\thanks{Corresponding author: Shi-Min Hu.}
\thanks{Tuo Li and Shi-Min Hu are with the BNRist, Department of Computer 
Science and Technology, Tsinghua University, Beijing 100084, China.}

\thanks{This work has been submitted to the IEEE for possible publication. 
Copyright may be transferred without notice, after which this version may no 
longer be accessible.}
}

\markboth{Journal of \LaTeX\ Class Files,~Vol.~14, No.~8, August~2021}%
{Shell \MakeLowercase{\textit{et al.}}: A Sample Article Using IEEEtran.cls for IEEE Journals}


\maketitle

\begin{abstract}
Detecting bugs in the Linux kernel remains challenging despite decades of 
research. Traditional static analysis can scale to the entire kernel, but often 
produces many false positives because it cannot effectively capture semantic 
information embedded in the kernel. Recent LLM-based agents can reason about 
such information, but applying them to a codebase as large as the Linux kernel 
is expensive and often requires processing substantial amounts of irrelevant 
information.

We present \sys, a typestate-guided agent with multi-dimensional kernel 
knowledge for cost-effective Linux bug detection. \sys first collects kernel 
information from multiple sources, including source code, comments, 
documentation, and build information, and constructs multi-dimensional kernel 
knowledge. Then, it performs an alias-aware typestate analysis to identify 
potential bugs and efficiently narrow the verification space. Finally, it 
employs an agent to verify these reports and eliminate false positives based on 
the constructed knowledge. By focusing the analysis on potential bug reports 
and leveraging precise evidence from the constructed knowledge, \sys 
significantly reduces the amount of evidence that must be analyzed during bug 
verification.

We evaluate \sys powered by DeepSeek-V4.1-Flash on Linux~6.16 for detecting 
null-pointer dereferences, use-before-initializations, and use-after-frees. 
\sys identifies 109 potential issues, of which 80 are confirmed as real bugs, 
yielding a false-positive rate of 26.6\%. Of these real bugs, 54 have been 
fixed in subsequent Linux versions, while the remaining bugs were previously 
unknown. We reported all previously unknown bugs to the developers and 22 of 
them have been confirmed at present. Notably, 8 bugs have been assigned CVE 
identifiers, demonstrating their security impact. The analysis of the entire 
Linux kernel incurs only approximately \$32 in API costs. These results 
demonstrate that \sys enables practical and cost-effective LLM-assisted bug 
detection at the scale of a production operating system kernel.
\end{abstract}


\section{Introduction}
\label{sec:introduction}
\IEEEPARstart{O}{perating} systems (OSes) form the foundation of modern 
computer systems. Bugs in OS kernels can lead to system crashes, malicious 
attacks, and other security problems~\cite{Talebi:Security21, Chen:Security20, 
Nicole:RTAS21, Corina:CCS17}. Detecting kernel bugs is therefore critical, but 
also difficult, due to the complexity and size of OS kernels.

Static analysis~\cite{Zhan:TSE22, Li:Security23, Suzuki:ISSREW20, Ma:SP23, 
Li:ASPLOS22, Zhai:FSE20, Lepers:EuroSys23, Bai:ATC22, Li:Security24, 
Cheng:FSE24} has been widely used for OS bug detection because it provides high 
code coverage, is easy to deploy, and does not require specific hardware or 
runtime environments. Among various static-analysis techniques, typestate 
analysis~\cite{Li:ASPLOS22, Cheng:FSE24, Das:PLDI02, Dhurjati:SAS06, 
Fink:TOSEM08, Strom:TSE86} is particularly attractive because many bugs can be 
naturally expressed as violations of state transitions, and new bug patterns 
can be easily supported by modifying the typestate specification. However, 
static analysis reasons about source code or intermediate representations 
rather than actual runtime executions. As a result, some reported bugs may not 
be feasible in real executions, leading to false positives. Prior works have 
incorporated various forms of sensitivity to improve 
precision~\cite{Das:PLDI02, Dhurjati:SAS06, Li:ASPLOS22, Yan:ICSE18, 
Xie:FSE03}. For example, PATA~\cite{Li:ASPLOS22} performs context-, flow-, 
path-, and field-sensitive typestate analysis to detect OS kernel bugs such as 
null-pointer dereferences and use-before-initializations. Nevertheless, even 
such highly sensitive static analyses can still report false positives because 
determining whether a reported bug is feasible often depends on semantic 
information, including comments, documentation, and even build information, all 
of which are difficult to model precisely using static analysis alone.

Large language models (LLMs) provide a promising opportunity to address this 
limitation. Unlike traditional static analysis, LLM-based agents can inspect 
source code, read documentation, interpret comments, and reason about semantic 
evidence distributed across these locations. These capabilities enable LLMs to 
infer developer intent and semantic relationships that are often difficult to 
capture through traditional program analyses.

However, directly feeding the entire Linux kernel to an LLM is infeasible due 
to the limited context window~\cite{Yang:SOSP25}. Some LLM-based 
approaches~\cite{Ruan:ICSE25, Sadia:arXiv25, Wang:NIPS24, Li:ASE25} use 
summaries to reduce the input context, but such approaches are less suitable 
for bug detection. Bug detection often relies on fine-grained code details, 
while summarization may omit information essential for bug verification.

A natural solution is to combine static analysis with LLM-based 
verification~\cite{Li:OOPSLA24, Du:ICSE26, Wen:TKDD24, Iranmanesh:arXiv25}. 
Static analysis first identifies potential bugs, and an LLM subsequently 
verifies them by repeatedly retrieving relevant evidence from the source code 
(e.g., retrieval-augmented generation, RAG). Nevertheless, such retrieval-based 
approaches can incur high API costs when applied to the Linux kernel. In 
practice, bug verification usually requires only a small amount of evidence, 
such as specific comments, documentation, symbol definitions, and symbol 
usages. Existing retrieval-based methods are typically based on lexical 
matching, keyword search, or symbol lookup. Due to the scale and complexity of 
the Linux kernel, retrieval often returns substantial amounts of irrelevant 
information. Such information consumes a significant portion of the LLM's 
context window and increases the effort required to identify the evidence that 
is actually relevant to verification, thereby increasing the overall cost of 
API usage for bug verification.

\begin{figure}[tbp]
	\centering
	\includegraphics[width=0.95\linewidth]{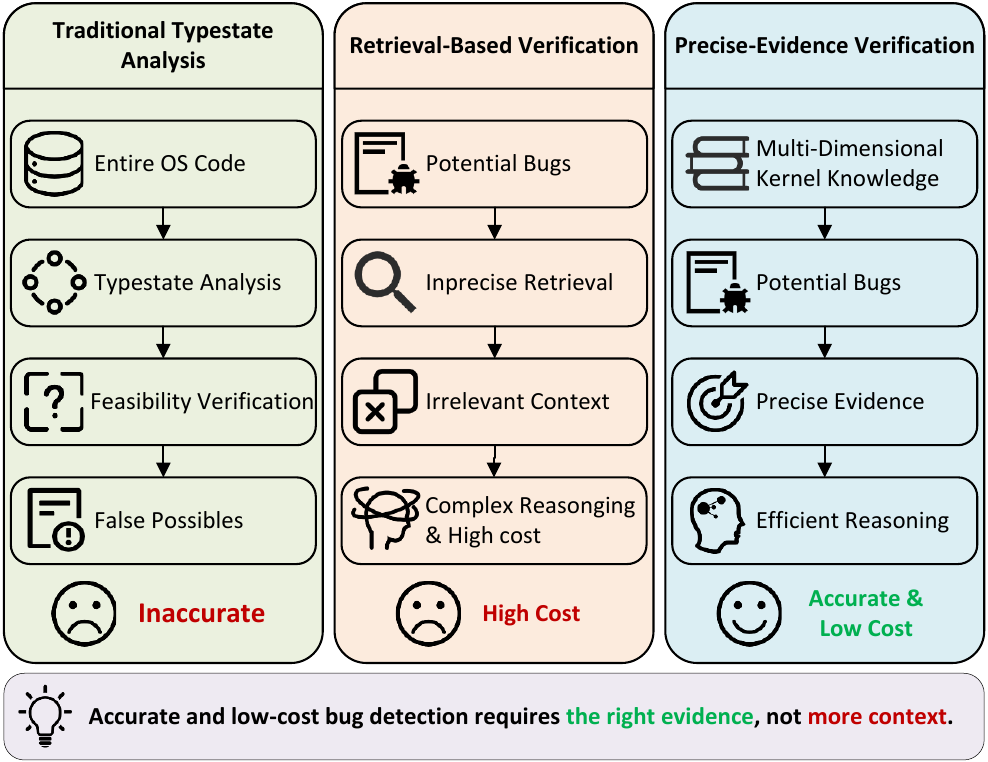}
	\caption{Limitations of existing approaches and our insight.}
	\label{fig_intro_insights}
\end{figure}

\PP{Insight.} Figure~\ref{fig_intro_insights} summarizes the limitations of 
existing approaches and illustrates the key insight behind our work: \emph{the 
right evidence is more important than more context}. For bug verification, a 
small amount of precise evidence is often more valuable than a large amount of 
loosely related context. An effective verification system should therefore 
directly localize bug-relevant evidence and present only the necessary 
information to the LLM, thereby minimizing irrelevant context, reducing 
reasoning complexity, and improving cost-efficiency.

Motivated by this insight, we propose \sys, a typestate-guided agent with 
multi-dimensional kernel knowledge for cost-effective bug detection. \sys 
collects kernel information from multiple sources, including source code, 
comments, documentation, and build information, and constructs 
multi-dimensional kernel knowledge. It then performs an alias-aware typestate 
analysis to identify potential bugs and narrow the verification space for the 
agent. Finally, \sys employs an agent to automatically retrieve bug-relevant 
evidence from the constructed knowledge and verify the feasibility of these 
potential bugs. Instead of exposing the agent to large amounts of loosely 
related context, \sys precisely localizes bug-relevant evidence and provides 
only the information necessary for verification. By minimizing irrelevant 
context and reducing reasoning effort, \sys enables practical and 
cost-effective bug verification.

Overall, we make three main contributions in this paper:

\begin{itemize}
	\item We collect kernel information from multiple sources, including source 
	code, comments, documentation, and build information. Based on this 	
	information, we construct multi-dimensional kernel knowledge. This 	
	knowledge enables accurate localization of bug-relevant evidence for 	
	automated verification.
	
	\item We propose \sys, a typestate-guided agent with multi-dimensional 		
	kernel knowledge for cost-effective bug detection. \sys combines 	
	alias-aware typestate analysis, which efficiently narrows the analyzing 	
	space, 	with precise evidence retrieval for verification. This enables \sys 
	to identify real bugs while substantially reducing API cost.

	\item We evaluate \sys on Linux~6.16 for null-pointer dereference, 
	use-before-initialization and use-after-free detection. \sys identifies 80 
	real bugs with a false-positive rate of 26.6\%. Of these issues, 26 are 
	previously unknown and 22 of them have been confirmed by the corresponding 
	developers following our reports or patch submissions.We are still awaiting 
	responses from the developers regarding the remaining 4 bugs. Besides, 8 
	bugs have been assigned CVE identifiers, demonstrating their security 
	impact. The analysis of the entire Linux kernel incurs only approximately 
	\$32 in API costs. These results demonstrate the practicality and 
	cost-effectiveness of LLM-assisted kernel bug detection.
\end{itemize}

\section{Motivation}
\label{sec:motivation}

In this section, we first introduce the limitations of traditional static 
analysis for bug detection. We then discuss the limitations of retrieval-based 
verification and motivate the design of our approach.

\subsection{Static Analysis}
\label{subsec:static_analysis}
Static analysis detects bugs by checking whether program states violate certain 
safety or correctness constraints. For example, a null-pointer dereference may 
occur when a pointer is dereferenced along a control-flow path where it can be 
NULL. To improve detection precision, static analysis often incorporates 
various sensitivities.

\begin{itemize}
	\item \PP{Context sensitivity.}	Context-sensitive analysis distinguishes a 
	function under different calling contexts (e.g. call chain) and computes 
	separate analysis results for each calling context.
	
	\item \PP{Flow sensitivity.} Flow-sensitive analysis respects the execution 
	order of program statements and computes distinct analysis results at 
	different program points.
	
	\item \PP{Path sensitivity.} Path-sensitive analysis reasons about 
	different execution paths separately. It uses path constraints and theorem 
	provers such as Z3~\cite{z3} to determine path feasibility.
	
	\item \PP{Field sensitivity.} Field-sensitive analysis distinguishes 
	individual fields within a data structure, treating each field as a 
	separate variable and analyzing them independently.
\end{itemize}

\begin{figure}[tbp]
	\centering
	\includegraphics[width=0.93\linewidth]{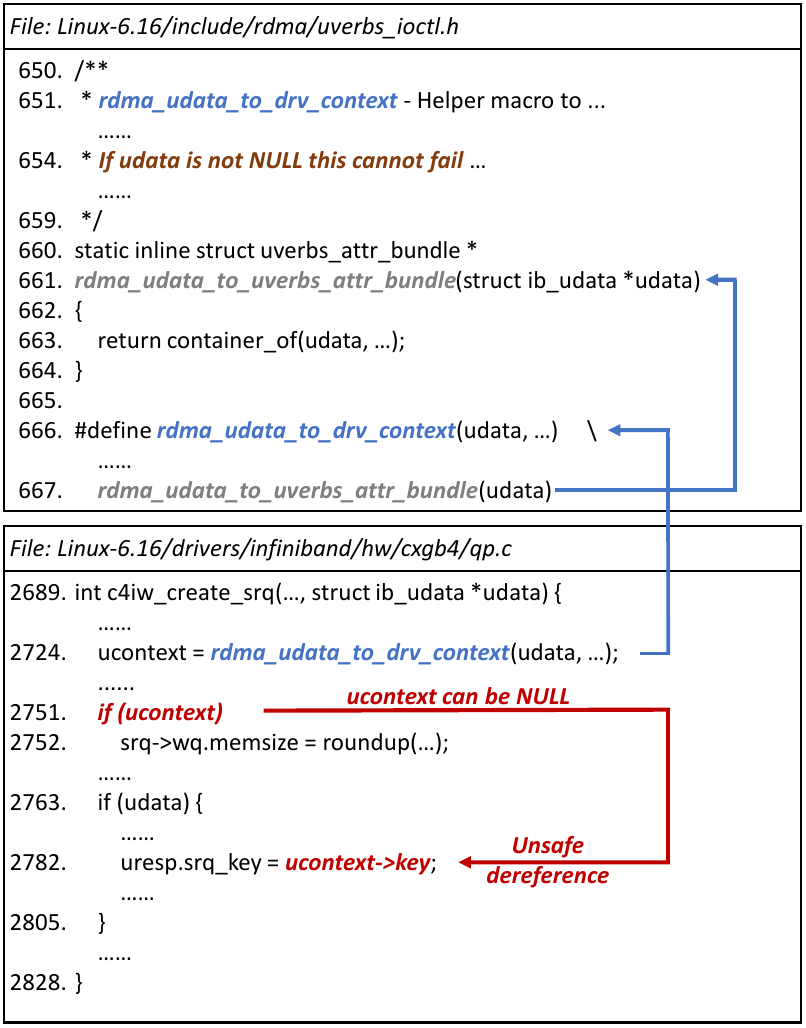}
	\figcaption{An example of null-pointer dereference detection.}
	\label{fig_motivation_demo_null}
\end{figure}

\begin{example}
\label{eg_semantic}
Figure~\ref{fig_motivation_demo_null} illustrates an example of path-sensitive 
detection of null-pointer dereferences. The analysis starts from the entry of 
{\tt c4iw\_create\_srq()} and explores different control-flow paths. For the if 
statement at Line~2751, the analysis observes a check on {\tt ucontext}, which 
indicates that it may be NULL. The analysis then follows the else branch, along 
which {\tt ucontext} is NULL. When reaching the if statement at Line~2763, the 
analysis reasons about the path condition in a path-sensitive manner. Since no 
explicit constraint is observed between {\tt udata} and {\tt ucontext}, the 
analysis concludes that {\tt udata} can be non-NULL even when {\tt ucontext} is 
NULL. After treating this path as feasible, the analysis continues along this 
path and eventually reports a null-pointer dereference caused by accessing the 
field {\tt key} of {\tt ucontext} at Line~2782.

However, {\tt ucontext} is obtained through a kernel helper macro {\tt 
rdma\_udata\_to\_drv\_context}. Tracing the macro definition at Line~666 
further reveals that the macro eventually invokes another helper function to 
retrieve an attribute bundle. The helper function is preceded by the comment 
``{\bf If udata is not NULL, this cannot fail}''. This comment implies that 
{\tt ucontext} can be NULL only when {\tt udata} is NULL. Consequently, the 
reported control-flow path is infeasible in practice, and the potential 
null-pointer dereference is a false positive.
\end{example}

This example illustrates a fundamental limitation of static analysis. Although 
advanced techniques such as path-sensitive analysis can precisely reason about 
control- and data-flow constraints, they cannot effectively utilize semantic 
information embedded in kernel-specific APIs, macros, comments, and 
documentation. As a result, even highly precise static-analysis techniques may 
still produce false positives due to the lack of semantic evidence.

\subsection{Retrieval-Based Verification}
\label{subsec:retrieval}
Large language models (LLMs) offer a promising approach to reasoning about 
semantic information in kernel code. However, directly analyzing the entire 
Linux kernel is impractical because of its enormous scale and the limited 
context windows of current LLMs. Consequently, existing approaches typically 
combine static analysis with retrieval-based verification. Static analysis 
first identifies potential bugs, and the LLM subsequently retrieves relevant 
evidence from the kernel codebase to verify the bug reports.

\begin{example}
\label{eg_retrieval}
To verify the potential null-pointer dereference in 
Figure~\ref{fig_motivation_demo_null}, an agent must understand the semantics 
of {\tt rdma\_udata\_to\_drv\_context()}. A simple keyword search in Linux~6.16 
returns 104 matches, including declarations, use sites, comments, and other 
references. Although only one match corresponds to the relevant definition, the 
agent must inspect many irrelevant candidates before locating the evidence 
necessary for verification. Furthermore, distinguishing definitions from use 
sites introduces additional reasoning overhead. As a result, a substantial 
portion of the limited context window and verification effort is spent on 
processing irrelevant information rather than analyzing the bug itself.
\end{example}

As illustrated in the example, LLMs can utilize semantic information beyond the 
reported bugs and help eliminate false positives that traditional static 
analysis cannot handle. Nevertheless, finding the required evidence is often 
costly. Existing approaches usually retrieve information from the kernel source 
tree based on keywords, which may return many unrelated results. Consequently, 
a substantial portion of the limited context window is consumed by irrelevant 
information, increasing both the reasoning complexity and the API cost of bug 
verification.

Motivated by these observations, we design \sys, a typestate-guided framework 
that combines alias-aware typestate analysis with multi-dimensional kernel 
knowledge. It first collects kernel knowledge from multiple dimensions, 
including source code, comments, documentation, and build information. Based on 
this multi-dimensional knowledge, \sys retrieves only the semantic evidence 
necessary to verify the potential bug reports identified by alias-aware 
typestate analysis. This avoids retrieving large amounts of irrelevant 
information based only on lexical matching.

\section{Design}
\label{sec:design}
In this section, we first give an overview of \sys 
(Section~\ref{subsec:overview}). We then describe how we construct 
multi-dimensional kernel knowledge (Section~\ref{subsec:knowledge}). Next, we 
introduce the alias-aware typestate analysis, which efficiently narrows the 
verification space by identifying potential bug candidates 
(Section~\ref{subsec:stage1}). Finally, we present the LLM-based bug 
verification agent (Section~\ref{subsec:stage2}).

\subsection{Overview}
\label{subsec:overview}

\begin{figure}[!t]
	\centering
	\includegraphics[width=0.85\linewidth]{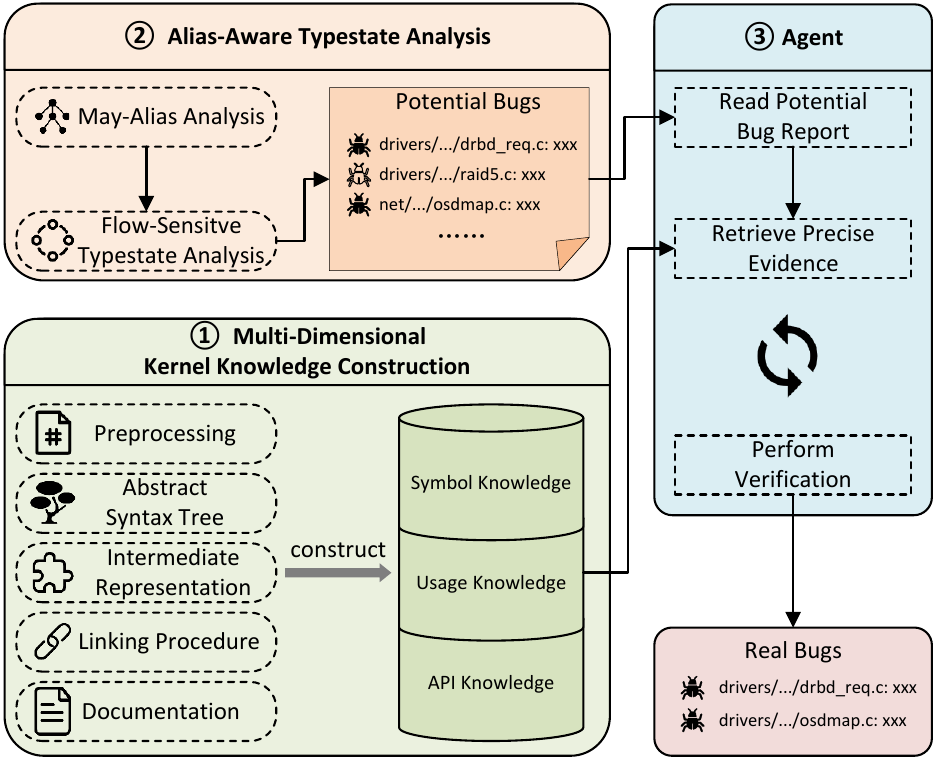}
	\caption{The overview of \sys.}
	\label{fig_technique_overview}
\end{figure}

Figure~\ref{fig_technique_overview} illustrates the overall design of \sys. It 
consists of three components: multi-dimensional kernel knowledge construction, 
alias-aware typestate analysis, and an LLM-based verification agent.

First, \sys collects kernel information from multiple sources, including source 
code, comments, documentation, and build information. Notably, build 
information includes code representations generated during compilation, such as 
abstract syntax trees (ASTs) and intermediate representations (IRs), as well as 
preprocessing and linking information. Based on this information, \sys 
constructs multi-dimensional kernel knowledge consisting of symbol knowledge, 
usage knowledge, and API knowledge. More importantly, \sys leverages 
preprocessing and linking information to establish precise mappings between 
symbol definitions and usages, enabling accurate localization of bug-relevant 
evidence. As a result, the agent can directly retrieve the most relevant 
evidence instead of searching through large amounts of unrelated kernel 
context, substantially reducing retrieval overhead. Since the knowledge 
construction process is independent of any specific bug type, it can be reused 
across different kernel bug detection tasks.

Second, \sys performs an alias-aware typestate analysis to efficiently identify 
potential bug candidates in the kernel code. This component serves as a 
candidate-reduction layer that significantly reduces the analyzing space for 
verification while conservatively preserving potentially real bugs. To achieve 
this goal, \sys incorporates may-alias information derived from an alias graph 
into a flow-sensitive typestate analysis. \sys reduces the analysis scope of 
the agent from millions of lines of kernel code to a small set of potential bug 
reports.

Finally, given the potential bug reports generated by the alias-aware typestate 
analysis, the agent retrieves precise evidence from the constructed 
multi-dimensional kernel knowledge and performs bug verification through 
iterative reasoning. By combining accurate code evidence retrieval with 
effective candidate reduction, \sys enables precise and cost-effective bug 
detection.

These three components are described in detail below.

\subsection{Multi-Dimensional Knowledge Construction}
\label{subsec:knowledge}
Since multi-dimensional kernel knowledge forms the foundation of our 
verification framework and plays a crucial role in enabling cost-effective bug 
verification, we first present its construction. Specifically, the knowledge 
consists of three complementary dimensions: symbol knowledge, usage knowledge, 
and API knowledge. We describe each dimension in detail below.

\PP{Symbol knowledge.} The Linux kernel contains various types of symbols, 
among which functions, structure types, and macros are particularly important. 
Specifically, kernel logic is largely implemented through functions and macros, 
while kernel data and state are organized through data structures. Therefore, 
knowledge of these symbols is essential for bug verification. The analysis 
collects the definitions of these symbols for subsequent agent-based 
verification. In addition, it collects their associated comments, which often 
indicate implicit constraints that are necessary for the agent to perform bug 
verification.

\begin{figure}[!t]
	\centering
	\includegraphics[width=0.7\linewidth]{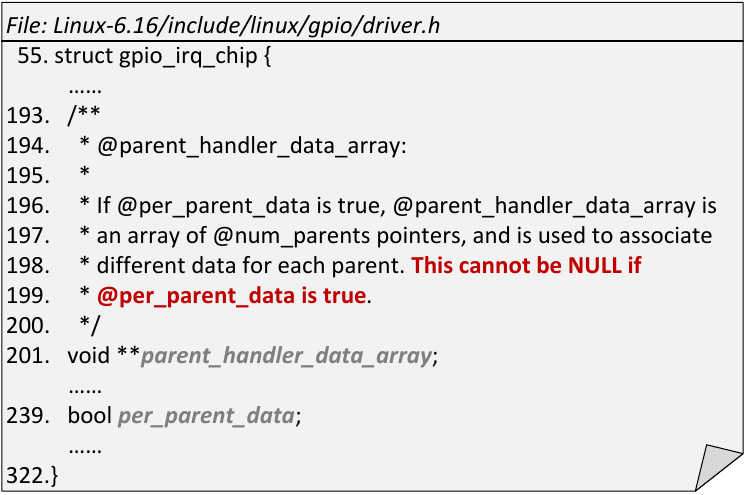}
	\caption{A symbol definition example with comments.}
	\label{fig_technique_demo_comment}
\end{figure}

\begin{example}
	\label{eg_comment}
	Figure~\ref{fig_technique_demo_comment} shows a structure type definition 	
	and its associated comment. The comment contains an implicit constraint: 	
	the field {\tt parent\_handler\_data\_array} must not be {\tt NULL} when 	
	{\tt per\_parent\_data} is true. Such constraints provide valuable evidence 
	for bug verification. If a potential null-pointer dereference involves {\tt 
	parent\_handler\_data\_array} and occurs along a path where {\tt 	
	per\_parent\_data} is guaranteed to be true, the reported bug is likely a 	
	false positive.
\end{example}

As illustrated by the example, both symbol definitions and their associated 
comments serve as important verification evidence. Although all such 
information is present in the source code, recovering such information directly 
through source-level static analysis is difficult due to the complexity of 
parsing and reasoning about raw kernel source files. Meanwhile, intermediate 
representations (IRs), which are commonly used in static analysis, discard most 
comments and other source-level information during compilation, resulting in 
the loss of valuable semantic information. Therefore, we construct symbol 
knowledge from abstract syntax trees (ASTs), which offer a structured 
representation of source code while retaining nearly all source-level 
information, including symbol definitions and comments. 
Algorithm~\ref{algo_ast} presents the procedure for constructing the symbol 
knowledge from the AST.

\begin{algorithm}[!t]
	\footnotesize
	\caption{Construction of symbol knowledge.}
	\label{algo_ast}
	\SetKwFunction{FConstructSymbolDef}{ConstructSymKnowledge}
	\SetKwFunction{FGetSymName}{GetSymName}
	\SetKwFunction{FGetNodeStart}{GetNodeStart}
	\SetKwFunction{FGetNodeEnd}{GetNodeEnd}
	\SetKwFunction{FGetPreSibling}{GetPreSibling}
	\SetKwFunction{FRecSymKnowledge}{RecSymKnowledge}
	\SetKwProg{Fn}{Function}{:}{}
	
	\Fn{\FConstructSymbolDef{$file$, $AST$}} {
		\ForEach{$n \in AST$} {
			\If{$n$ is symbol definition} {
				$sym\_name \leftarrow$ \FGetSymName{$n$}\;
				$start\_line \leftarrow$ \FGetNodeStart{$n$}\;
				$end\_line \leftarrow$ \FGetNodeEnd{$n$}\;
				$pre\_n \leftarrow$ \FGetPreSibling{$n$}\;
				\While{$pre\_n$ is a comment node} {
					$start\_line \leftarrow$ \FGetNodeStart{$pre\_n$}\;
					$pre\_n \leftarrow$ \FGetPreSibling{$pre\_n$}\;
				}
				\FRecSymKnowledge{$sym\_name$, $file$, $start\_line$, 
				$end\_line$}\;
			}
		}
	}
\end{algorithm}

For each symbol-definition node (Lines~2--3), the analysis first obtains the 
symbol name and the source range of the definition (Lines~4--6). It then 
iteratively examines the preceding sibling nodes in the AST (Lines~7--10). If a 
preceding sibling is a comment node, the start position of the symbol 
definition is extended to include that comment (Line~9). This process continues 
until a non-comment node is encountered. Consequently, all contiguous comments 
immediately preceding the symbol definition are associated with the symbol. 
Finally, the symbol name, the file where the symbol is defined, and the 
complete source-code range covering both the definition and its associated 
comments are recorded in symbol knowledge (Line~11). By preserving precise 
source-code locations, the analysis enables the agent to accurately retrieve 
the original symbol definition and comments as verification evidence.

\PP{Usage knowledge.} For a symbol usage statement, such as a function call, 
macro invocation, or structure-variable declaration, it is important to 
accurately identify the corresponding symbol knowledge, including the symbol 
definition and associated comments. Such usage knowledge is essential for 
performing precise and cost-effective interprocedural analysis across files and 
even kernel modules. However, establishing the mapping between symbol usages 
and their corresponding knowledge is challenging in the Linux kernel due to its 
scale and complexity.

On the one hand, a symbol and its usages are often distributed across different 
source files or even different modules. The connections between them are 
established implicitly through header inclusions and the linking process, 
making such connections difficult to recover through retrieval-based methods 
alone. On the other hand, the kernel contains a large number of symbols with 
identical names, while many symbol names also appear as substrings of other 
symbols. Consequently, retrieval techniques based on lexical matching or 
keyword search frequently return a substantial amount of irrelevant 
information. Such irrelevant information consumes the limited context window 
and increases the effort required to identify bug-relevant evidence, thereby 
significantly increasing the overall API cost of verification.

Based on these observations, we employ a compilation-based strategy to 
construct usage knowledge. The analysis first hooks into the preprocessing 
stage, when header inclusions are expanded, and records all header-inclusion 
dependencies for each source file, including nested ones. It then hooks into 
the linking stage and collects linkage information, such as which source files 
are linked into the same target.

For each symbol usage statement, the analysis first searches the symbol 
knowledge using the symbol name. Since multiple symbols in the kernel may share 
the same name, this step can produce several candidate definitions. To identify 
the correct one, the analysis checks whether any candidate is defined in the 
current source file or in one of its included header files. If such a candidate 
exists, it is selected directly. Otherwise, the analysis searches for candidate 
definitions located in source files that belong to the same compilation target 
according to the collected linkage information. If a match is found, the 
corresponding symbol knowledge is returned. Finally, if no matching definition 
can be identified through either header dependencies or linkage relationships, 
the symbol is typically globally visible and shared across the kernel. In this 
case, the analysis returns the one with external linkage as the corresponding 
symbol knowledge.

After identifying the precise symbol knowledge for a symbol usage statement, 
the analysis records the mapping between the usage statement and the resolved 
symbol knowledge as usage knowledge. This mapping enables the agent to directly 
retrieve bug-relevant evidence without repeatedly resolving symbol references.

\PP{API knowledge.} Kernel documentation is another important source of 
knowledge. As one of the largest and most complex open-source software 
projects, the Linux kernel provides extensive documentation to help developers 
understand kernel APIs and contribute correct code. In addition to describing 
the functionality of APIs, kernel documentation often specifies implicit 
semantic constraints, such as failure conditions, return values, and usage 
requirements. Such API knowledge provides valuable verification evidence that 
is quite difficult to infer from source code alone and can significantly assist 
subsequent bug verification.

\begin{figure}[!t]
	\centering
	\includegraphics[width=0.7\linewidth]{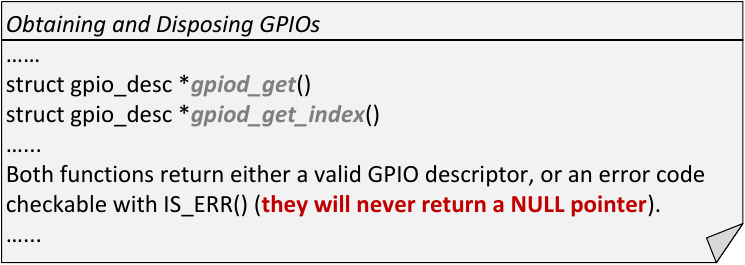}
	\caption{An example of kernel API documentationment.}
	\label{fig_technique_demo_doc}
\end{figure}

\begin{example}
	\label{eg_doc}
	Figure~\ref{fig_technique_demo_doc} shows an excerpt from the documentation 
	of {\tt gpiod\_get()} and {\tt gpiod\_get\_index()}. According to the 	
	documentation, these functions never return {\tt NULL}. This knowledge is 	
	valuable for bug verification. Specifically, after the return value passes 	
	an {\tt IS\_ERR} check, dereferencing it is guaranteed to be safe. Such 	
	evidence is difficult to recover using traditional static analysis alone, 	
	highlighting the importance of incorporating documentation-derived API 	
	knowledge.
\end{example}

To construct API knowledge, we parse the kernel documentation and associate 
each documented API with its corresponding documentation block, which is then 
recorded as part of the API knowledge. The resulting API knowledge can be 
directly queried by the agent to assist in verifying potential bug reports, 
providing evidence that is difficult to infer from source code and comments 
alone.

Together, these three dimensions provide complementary verification evidence 
for different bug detection tasks. Symbol knowledge preserves source-level 
definitions and associated comments, usage knowledge enables precise resolution 
of symbol references across files and modules, and API knowledge provides 
semantic constraints documented outside the source code. With this knowledge, 
\sys allows the agent to directly retrieve bug-relevant information instead of 
repeatedly searching through large amounts of kernel code and documentation. As 
a result, the verification process becomes more cost-effective while remaining 
applicable to different kernel bug detection tasks.

\subsection{Alias-Aware Typestate Analysis}
\label{subsec:stage1}
Typestate analysis is an important layer for locating potential bugs and 
narrowing the verification scope for the agent. Therefore, it should not only 
maintain a small candidate set, but also achieve high recall to retain as many 
bugs as possible. Existing techniques struggle to satisfy both requirements 
simultaneously. For example, must-alias analysis improves scalability by 
discarding many alias relationships, which reduces recall. In contrast, 
path-based analysis calculates all alias relationships and tracks all pointer 
states along each control-flow path, but incurs substantial analysis overhead 
and may miss some bugs when deep paths are truncated

Unlike these approaches, our alias-aware typestate analysis performs may-alias 
analysis based on an alias graph, which conservatively retains alias 
relationships in kernel code and thus helps maintain high recall. Based on the 
obtained alias relationships, the analysis performs a flow-sensitive typestate 
tracking. At control-flow join points, it conservatively merges the states of 
aliased pointers across different control-flow paths, enabling efficient 
analysis while preserving bug candidates for subsequent verification.

\PP{May-alias analysis.} Our alias-aware typestate analysis performs a may 
alias analysis to capture field-sensitive alias relationships in kernel code, 
which are essential for subsequent typestate analysis. To handle complex 
pointer relationships induced by data structures, it employs an alias graph to 
represent alias relationships, following prior works~\cite{Li:ASPLOS22, 
Kastrinis:CC18}. 

An alias graph is defined as a 2-tuple $G = \langle N, E \rangle$, where $N$ is 
a node set and each node represents an alias class. $E$ is a set of labeled 
edges. Each edge labeled by a structure field or the dereference operator 
``$*$'', indicating how the abstract object is accessed. Variables whose access 
paths end at the same node are aliased. Following prior work~\cite{Li:ASPLOS22, 
Kastrinis:CC18}, alias relationships are tracked by processing MOVE ($v_1 = 
v_2$), STORE ($*v_2 = v_1$), LOAD ($v_1 = *v_2$) and GEP ($v_1 = \&v_2 
\texttt{->} f$) instructions and updating the alias graph accordingly.

Unlike path-based~\cite{Li:ASPLOS22} or must-alias~\cite{Kastrinis:CC18}
approaches, our analysis adopts a may-alias strategy to helps maintain high 
recall. It conservatively merges alias information from all incoming 
control-flow paths at each join point, thereby conservatively preserving alias 
relationships for subsequent typestate analysis. Algorithm~\ref{algo_union_ag} 
presents the merging procedure in detail.

\begin{algorithm}[!t]
	\footnotesize
	\caption{Merging operation of alias graphs.}
	\label{algo_union_ag}
	\SetKwFunction{FUnionNode}{MergeNode}
	\SetKwFunction{FUnionAliasGraphs}{MergeAliasGraphs}
	\SetKwFunction{FSize}{size}
	\SetKwFunction{FUnion}{union}
	\SetKwFunction{FFind}{find}
	\SetKwFunction{FSearch}{search}
	\SetKwFunction{FRecord}{record}
	\SetKwFunction{FGetNode}{GetNode}
	\SetKwProg{Fn}{Function}{:}{}
	
	\Fn{\FUnionNode{$n_i$, $n_j$, $ag_i$, $ag_j$, $ufset$}} {
		$worklist \leftarrow \langle n_i, n_j \rangle$\;
		$record \leftarrow \Phi$\;
		\While{$worklist \neq \Phi$}{
			select and remove $\langle n_i, n_j \rangle$ from $worklist$\;
			$ufset \hookleftarrow$ \FUnion{$n_i$, $n_j$, $ufset$}\;
			\ForEach{$n'_i \xleftarrow{l} n_i \in ag_i$}{
				\If{$n'_j \xleftarrow{l} n_j \in ag_j$}{
					\If {$\langle n'_i, n'_j \rangle \notin record$} {
						$record \hookleftarrow \langle n'_i, n'_j \rangle$\;
						$worklist \hookleftarrow \langle n'_i, n'_j \rangle$\;
					}
				}
			}
		}
		\Return{$ufset$}
	}
	
	\Fn{\FUnionAliasGraphs{$prog$, $ag\_vec$}} {
		$ufset \leftarrow \Phi$\;
		$merged\_ag \leftarrow \Phi$\;
		$ag\_size \leftarrow$ \FSize{$ag\_vec$}\;
		\For{$i \leftarrow 1$ \KwTo $ag\_size$} {
			\For{$j \leftarrow i + 1$ \KwTo $ag\_size$} {
				$ag_i \leftarrow ag\_vec[i]$\;
				$ag_j \leftarrow ag\_vec[j]$\;
				\ForEach{$v \in prog$}{
					$n_i \leftarrow$  \FGetNode{$v$, $ag_i$}\;
					$n_j \leftarrow$  \FGetNode{$v$, $ag_j$}\;
					$ufset \hookleftarrow$ \FUnionNode{$n_i$, $n_j$, 
					$ag_i$, $ag_j$, $ufset$}\;
				}
			}
		}
		\ForEach{$i \leftarrow 1$ \KwTo $ag\_size$}{
			$ag_i \leftarrow ag\_vec[i]$\;
			\ForEach{$n \in ag_i$} {
				$n' \leftarrow$ \FFind{$n$, $ufset$}\;
				\ForEach{$v \in n$} {
					$n' \hookleftarrow v$
				}
				$mreged\_ag \hookleftarrow n'$
			}
			\ForEach{$n_{src} \xleftarrow{l} n_{dst} \in ag_i$}{
				$n'_{src} \leftarrow$ \FFind{$n_{src}$, $ufset$}\;
				$n'_{dst} \leftarrow$ \FFind{$n_{dst}$, $ufset$}\;
				$merged\_ag \hookleftarrow n'_{src} \xleftarrow{l} n'_{dst}$
			}
		}
		\Return{$merged\_ag$}
	}
\end{algorithm}

Given the program $prog$ and a vector of control-flow-path-specific alias 
graphs $ag\_vec$, it outputs a unified alias graph that conservatively 
preserves alias relationships across different control-flow paths. The merging 
operation consists of two phases. In the first phase (Lines~17--24), the 
algorithm iterates over each pair of alias graphs (Lines~17--18) and uses a 
union-find set to identify nodes from different control-flow paths that may 
belong to the same alias class. For each program variable, it retrieves the 
corresponding nodes from the two graphs (Lines~21--23) and applies a 
worklist-based procedure to iteratively unify them (Lines~4--11). The worklist 
procedure repeatedly processes node pairs. Specifically, for each outgoing edge 
labeled $l$ from the first node (Line~7), if the second node has a matching 
outgoing edge with the same label (Line~8), the destination node pair is added 
to the worklist if not processed before (Lines~9--11). This ensures that alias 
relationships between structure variables are consistently propagated to their 
fields, including nested fields reachable via identical access paths. In the 
second phase (Lines~25--35), the algorithm constructs the merged alias graph 
using the union-find results. For each node in each alias graph, it finds the 
representative node in the union-find set (Lines~25--28), transfers all 
variables in the original node to it (Lines~29--30), and adds it to the merged 
alias graph (Line~31). The algorithm then maps each edge in the original alias 
graphs to the merged alias graph similarly (Lines~32--35). At last, the 
algorithm returns the final merged alias graph (Line~36), which captures the 
merged alias relationships at the join point of different control-flow paths.

\PP{Flow-sensitive typestate tracking.} Based on the alias relationship, our 
approach performs flow-sensitive typestate tracking, similar to prior 
works~\cite{Cheng:FSE24, Li:ASPLOS22}. Typestate analysis is modeled as a 
finite-state machine (FSM) that updates the state of each variable according to 
program instructions. A bug is reported when a variable reaches an illegal 
state.

Unlike prior work~\cite{Li:ASPLOS22} , our analysis conservatively merges the 
typestates of aliased variables at control-flow joint points, retaining the 
state that is most likely to indicate a bug. For example, consider a 
null-pointer scenario: given a pointer $p$ from path $path_1$ in state $NULL$, 
and an alias pointer $q$ from path $path_2$ in state $NonNULL$, both $p$ and 
$q$ are transferred to state $NULL$ at the joint point of these two paths.

\begin{figure}[!t]
	\centering
	\includegraphics[width=0.95\linewidth]{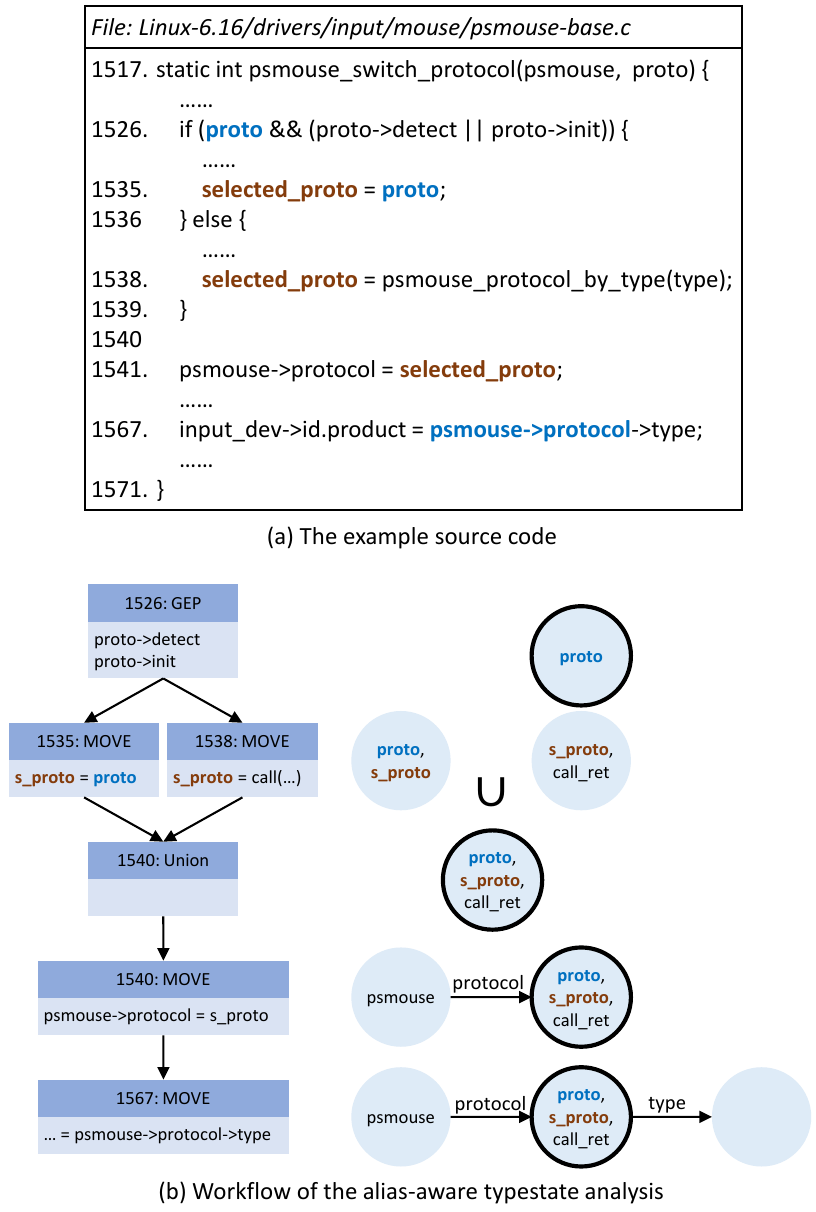}
	\caption{An example of alias-aware typestate analysis.}
	\label{fig_technique_demo_typestate}
\end{figure}

\begin{example}
\label{eg_typestate}
Figure~\ref{fig_technique_demo_typestate} illustrates our alias-aware typestate 
analysis. Figure~\ref{fig_technique_demo_typestate}(a) shows the example code, 
and Figure~\ref{fig_technique_demo_typestate}(b) presents the simplified 
control-flow graph and analysis process. Here, {\tt selected\_proto} is 
abbreviated as {\tt s\_proto}, and the function call at Line~1538 returns {\tt 
call\_ret}. Circles with black edges indicate aliased pointers whose state is 
$NULL$. In this example, {\tt proto} is checked by an if statement and may be 
$NULL$. Along the true branch, its typestate is transferred to $NULL$, while 
along the false branch it remains $NonNULL$. Through MOVE operations, {\tt 
s\_proto} becomes an alias of {\tt proto} on the true branch and an alias of 
{\tt call\_ret} on the false branch. At the join point, alias sets from both 
branches are merged, causing the typestates of all aliased pointers to be 
conservatively merged into $NULL$, indicating that all aliased pointers may be 
NULL. After the join, {\tt s\_proto} is assigned to {\tt psmouse->protocol} and 
later dereferenced at Line~1567, potentially leading to a null-pointer 
dereference. Nevertheless, this dereference cannot occur in practice: when {\tt 
proto} is $NULL$, {\tt s\_proto} receives the return value of {\tt 
psmouse\_protocol\_by\_type()} instead of {\tt proto}. This false positive 
results from the conservative may-alias analysis and is subsequently eliminated 
by our LLM-based agent.
\end{example}

\subsection{The LLM-Based Agent}
\label{subsec:stage2}

Our alias-aware typestate analysis can efficiently identify potential bug 
candidates, but it inevitably introduces a substantial number of false 
positives. These false positives mainly arise from two sources. First, the 
analysis is a may analysis, which conservatively merges possible typestates and 
thus may report infeasible bug reports, as illustrated in 
Example~\ref{eg_typestate}. Second, traditional static analysis has limited 
ability to understand the semantic intent of the analyzed code, as shown in 
Example~\ref{eg_semantic}. To distinguish real bugs from the reports produced 
by the alias-aware typestate analysis, we implement a practical LLM-based agent 
and equip it with a set of tools to retrieve necessary evidence from the 
constructed multi-dimensional kernel knowledge.

Given a potential bug report, the agent first examines the report to understand 
the key program points and involved symbols. It then iteratively reasons about 
the report and retrieves relevant evidence from the constructed 
multi-dimensional kernel knowledge. This process continues until the agent can 
determine whether the reported bug is feasible in a real execution. Finally, 
the agent outputs the verification result and a brief summary of the supporting 
evidence for human reference.

\begin{figure}[!t]
	\centering
	\includegraphics[width=0.9\linewidth]{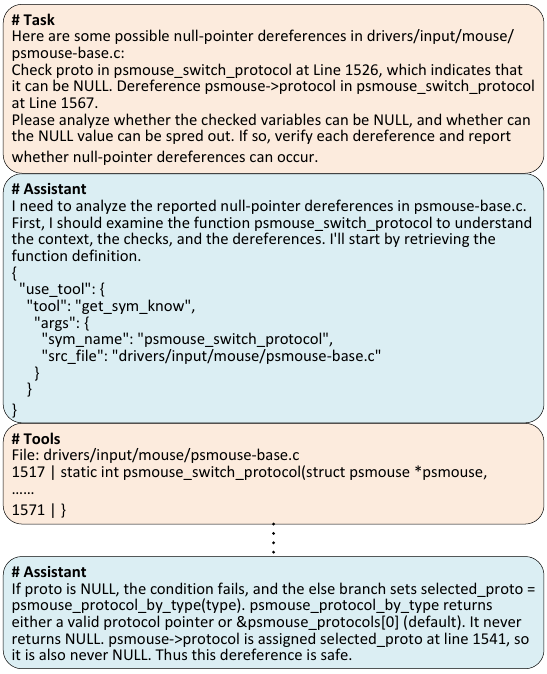}
	\caption{An example of bug verification of the agent.}
	\label{fig_technique_demo_agent}
\end{figure}

\begin{example}
\label{eg_agent}
Figure~\ref{fig_technique_demo_agent} presents an example illustrating how our 
LLM-based agent determines whether a potential null-pointer dereference 
reported by the alias-aware typestate analysis is feasible. Given the bug 
report corresponding to the example shown in 
Figure~\ref{fig_technique_demo_typestate}, the agent first retrieves the 
relevant symbol knowledge using the {\tt get\_sym\_know} tool. It then analyzes 
the retrieved kernel information and repeatedly invokes tools to collect and 
examine evidence related to the reported null-pointer dereference. For brevity, 
some intermediate interactions between the agent and the tools are omitted from 
Figure~\ref{fig_technique_demo_agent}. 

Based on the collected evidence, the agent determines that when {\tt proto} is 
NULL, {\tt s\_proto} is assigned to the return value of {\tt 
psmouse\_protocol\_by\_type()}. Further inspection of this function reveals 
that it never returns NULL, and thus the pointer {\tt psmouse->protocol} cannot 
be NULL. Therefore, the agent concludes that the reported potential 
null-pointer dereference is a false positive.
\end{example}

\section{Implementation}
\label{sec:implementation}
Based on the above techniques, we implement \sys, a typestate-guided agent with 
multi-dimensional kernel knowledge for cost-effective bug detection. The 
implementation consists of the following components.

\PP{Multi-dimensional kernel knowledge.} \sys constructs multi-dimensional 
kernel knowledge from kernel source code, documentation, and the compilation 
workflow. It uses kernel-doc to extract API documentation, tree-sitter to 
collect symbol definitions and associated comments, Clang LibTooling to recover 
inclusion relationships, LLVM IR analysis to identify symbol usages, and 
compilation hooks to collect linkage information. The collected knowledge is 
stored in JSON files and a SQLite database for efficient retrieval.

\PP{Alias-aware typestate analysis.} \sys performs alias-aware typestate 
analysis on LLVM bytecode. It starts from functions without callers and 
performs a may-alias analysis to identify alias relationships. Based on the 
computed alias information, it employs flow-sensitive typestate tracking to 
identify potential bugs. The generated bug reports, together with their source 
locations and analysis metadata (e.g., function name, line number, and file 
name), are stored in a database for subsequent verification.

\PP{LLM-based agent.} \sys employs an LLM-based agent to verify potential bug 
reports. We currently instantiate the agent using the DeepSeek-V4.1-Flash API.  
Given a potential bug report, the agent iteratively retrieves relevant evidence 
from multi-dimensional kernel knowledge and determines whether the reported bug 
is feasible. The final verification result and a brief evidence summary are 
returned as the verification output.

\PP{Supported bug types.} We implement a typestate framework for bug detection. 
In the current implementation, we focus on null-pointer dereference, 
use-before-initialization and use-after-free detection. The framework can be 
easily extended to support other bug types, such as double locking and memory 
leaks, by defining different typestate transition rules.
\section{Evaluation}
\label{sec:evaluation}

We evaluate \sys on Linux~6.16. We compile the kernel with the {\tt 
allyesconfig} configuration to enable as much kernel code as possible for the 
x86-64 architecture. All experiments are conducted on an x86-64 machine 
equipped with an Intel Core processor running at 2.90\,GHz, with 16 logical 
cores and 64\,GB of RAM. For the LLM-based agent, we use the 
DeepSeek-V4.1-Flash model with a temperature setting of 0.7.

\subsection{Bug Detection}
\label{sbsec:bug_detection}

We run \sys to automatically detect null-pointer dereferences (NPDs), 
use-before-initializations (UBIs), and use-after-frees (UAFs). The analysis 
consists of two stages. In the first stage, \sys performs alias-aware typestate 
analysis to detect potential issues. In the second stage, it employs the 
LLM-based agent with multi-dimensional kernel knowledge to distinguish real 
bugs from false positives among the candidates reported in the first stage. 
Table~\ref{tbl_evaluation_bug} summarizes the analysis results. In this table, 
lines of code are measured using CLOC~\cite{cloc}.

\begin{table}[!t]
	\centering
	\caption{Analysis results of \sys.}
	\label{tbl_evaluation_bug}
	\setlength{\extrarowheight}{1.5pt}
	\begin{tabular}{lll|c}
		\hline
		\multicolumn{3}{c|}{Description}                                        
		                                       & Result      \\ \hline
		\multicolumn{1}{l|}{\multirow{2}{*}{Code}}   & 
		\multicolumn{2}{l|}{Source files (analyzed/all)}                & 
		25.5\,K/35.7\,K \\ \cline{2-4} 
		\multicolumn{1}{l|}{}                        & \multicolumn{2}{l|}{Code 
		lines (analyzed/all)}                   & 15.6\,M/18.9\,M \\ \hline
		\multicolumn{1}{l|}{\multirow{5}{*}{Static}} & 
		\multicolumn{1}{l|}{\multirow{4}{*}{Bugs}}   & NPD              & 
		10{,}669       \\ \cline{3-4} 
		\multicolumn{1}{l|}{}                        & 
		\multicolumn{1}{l|}{}                        & UBI              & 
		192         \\ \cline{3-4} 
		\multicolumn{1}{l|}{}                        & 
		\multicolumn{1}{l|}{}                        & UAF              & 
		286         \\ \cline{3-4} 
		\multicolumn{1}{l|}{}                        & 
		\multicolumn{1}{l|}{}                        & Total            & 
		11{,}147       \\ \cline{2-4} 
		\multicolumn{1}{l|}{}                        & \multicolumn{2}{l|}{Time 
		consumption}                                 & 336\,min      \\ \hline
		\multicolumn{1}{l|}{\multirow{8}{*}{Agent}}  & 
		\multicolumn{1}{l|}{\multirow{4}{*}{Bugs}}   & NPD (real/all)   & 
		74/101       \\ \cline{3-4} 
		\multicolumn{1}{l|}{}                        & 
		\multicolumn{1}{l|}{}                        & UBI (real/all)   & 
		5/7         \\ \cline{3-4} 
		\multicolumn{1}{l|}{}                        & 
		\multicolumn{1}{l|}{}                        & UAF (real/all)   & 
		1/1         \\ \cline{3-4} 
		\multicolumn{1}{l|}{}                        & 
		\multicolumn{1}{l|}{}                        & Total (real/all) & 
		80/109      \\ \cline{2-4} 
		\multicolumn{1}{l|}{}                        & 
		\multicolumn{1}{l|}{\multirow{3}{*}{Tokens}} & In (cache hit)   & 
		1084.6\,M     \\ \cline{3-4} 
		\multicolumn{1}{l|}{}                        & 
		\multicolumn{1}{l|}{}                        & In (cache miss)  & 
		80.4\,M     \\ \cline{3-4} 
		\multicolumn{1}{l|}{}                        & 
		\multicolumn{1}{l|}{}                        & Out              & 
		27.2\,M       \\ \cline{2-4} 
		\multicolumn{1}{l|}{}                        & \multicolumn{2}{l|}{Time 
		consumption}                                 & 11\,h         \\ \hline
	\end{tabular}
\end{table}

\PP{Code.} In total, \sys analyzes 15.6\,M lines of code across 25.5\,K source 
files. The remaining 3.3\,M lines of code in 10.2\,K source files are not 
analyzed because they are not enabled by the compilation configuration.

\PP{Static analysis.} Our alias-aware typestate analysis produces 11{,}147 
reports, including 10{,}669 NPDs, 192 UBIs and 286 UAFs. The analysis took 
336\,minutes, demonstrating the efficiency and scalability of our alias-aware 
typestate analysis.

\PP{Agent.} To identify true positives, we submit all 11{,}147 reported issues 
to our LLM-based agent for further analysis. The agent filters these reports 
down to 109 potential issues (including 101 NPDs, 7 UBIs, and 1 UAF) within 11 
hours using 16 threads. It worth noting that the actual processing time is 
highly dependent on network conditions and the rate limits imposed by LLM API 
providers. In total, the agent consumes approximately 1{,}165.0\,M input tokens 
and 27.2\,M output tokens, at a total cost of approximately \$32. On average, 
each issue requires 0.105\,M input tokens and 0.002\,M output tokens, costing 
approximately \$0.003. These results demonstrate the cost efficiency of our 
agent. By leveraging the multi-dimensional kernel knowledge to provide relevant 
evidence for verification, the agent avoids retrieving and processing large 
amounts of irrelevant kernel code and documentation, thereby reducing token 
consumption and analysis costs.

We manually reviewed all 109 reports generated by the agent and confirmed 80 as 
real bugs, including 74 NPDs, 5 UBIs, and 1 UAF, yielding a false-positive rate 
of 26.6\%. We further examined the latest Linux release (v7.3.1) and found that 
54 of these bugs had already been fixed in subsequent kernel versions. We 
reported the remaining 26 bugs to the corresponding developers, of which 22 
have been confirmed, while responses to the other 4 are still pending.

\PP{Security impact of the found bugs.} We manually reviewed the source code 
corresponding to the real bugs and make the following observations.

(1) The 74 NPDs can cause kernel crashes and potentially lead to denial of 
service (DoS). They are difficult to trigger during normal execution or dynamic 
testing, as they are often introduced under exceptional conditions, such as 
memory allocation failures. Consequently, these bugs can remain undetected in 
the kernel codebase for a long time.

Moreover, 18 cases do not directly dereference NULL pointers. Instead, they 
pass non-base fields (i.e., fields other than the first field of a structure) 
to other functions. This can bypass NULL checks in the callee functions because 
the resulting arguments are non-NULL but invalid low addresses. More 
critically, in 7 cases, a non-base field is assigned to a field in another 
important data structure. As a result, NULL checks on the resulting pointer can 
be bypassed, and the bug may be triggered whenever and wherever the pointer is 
subsequently dereferenced. These cases are particularly difficult to debug 
because the root cause (i.e., where the pointer becomes NULL) may be far 
removed from the eventual crash site.

Additionally, one case involves a code fragment with multiple issues, including 
a null-pointer dereference, double completion, and resource leaks. We fixed all 
these issues together. Another case involves a data race, requiring the related 
kernel code to be refactored to introduce appropriate synchronization 
mechanisms.

(2) Among the 5 UBIs, 3 cases involve uninitialized structure fields that serve 
as flags and may lead to unpredictable control-flow behavior. The other 2 cases 
may result in information leakage through kernel logs or to unprivileged users.

(3) The one UAF may cause kernel crashes or memory corruption, depending on how 
the freed memory is subsequently accessed or reused.

Among the 26 previously unknown bugs, 24 cases can cause DoS. Additionally, 6 
cases involve non-base fields being passed to other functions, potentially 
bypassing NULL checks; 1 case involves a non-base field assignment that may 
propagate an invalid value across components; 1 case involves a NULL pointer 
dereference accompanied by double completion and resource leaks; 1 case 
involves a race condition requiring proper synchronization; 1 case can cause 
kernel crashes or memory corruption; and 1 case involves an uninitialized field 
that may lead to unpredictable control-flow behavior. Moreover, 8 bugs has 
critical security impact and have been assigned CVE identifiers after our 
patches are merged to the stable branch. Table~\ref{tbl_evaluation_cve} shows 
the details of these 8 bugs.

\begin{table}[!t]
	\centering
	\caption{Details of assigned CVE IDs.}
	\label{tbl_evaluation_cve}
	\setlength{\extrarowheight}{1.5pt}
	\begin{tabular}{c|c|c|c}
		\hline
		CVE ID         & Module              & Type       & Impact   \\ \hline
		CVE-2026-64245 & Framebuffer         & UAF        & High     \\
		CVE-2026-97414 & ALSA SoC            & NPD        & N/A      \\
		CVE-2026-31436 & Intel IDXD          & NPD        & Critical \\
		CVE-2026-43313 & ACPI Processor      & NPD        & Medium   \\
		CVE-2026-43300 & DRM Panel           & NPD        & Medium   \\
		CVE-2026-22991 & Ceph                & NPD        & High     \\
		CVE-2025-71291 & Broadcom VK         & NPD        & Medium   \\
		CVE-2025-71135 & RAID5               & NPD        & Medium   \\ \hline
	\end{tabular}
\end{table}

\subsection{Case Studies of Bug Detection}
\label{sbsec:evaluation_case_study}

\begin{figure}[!t]
	\centering
	\includegraphics[width=0.92\linewidth]{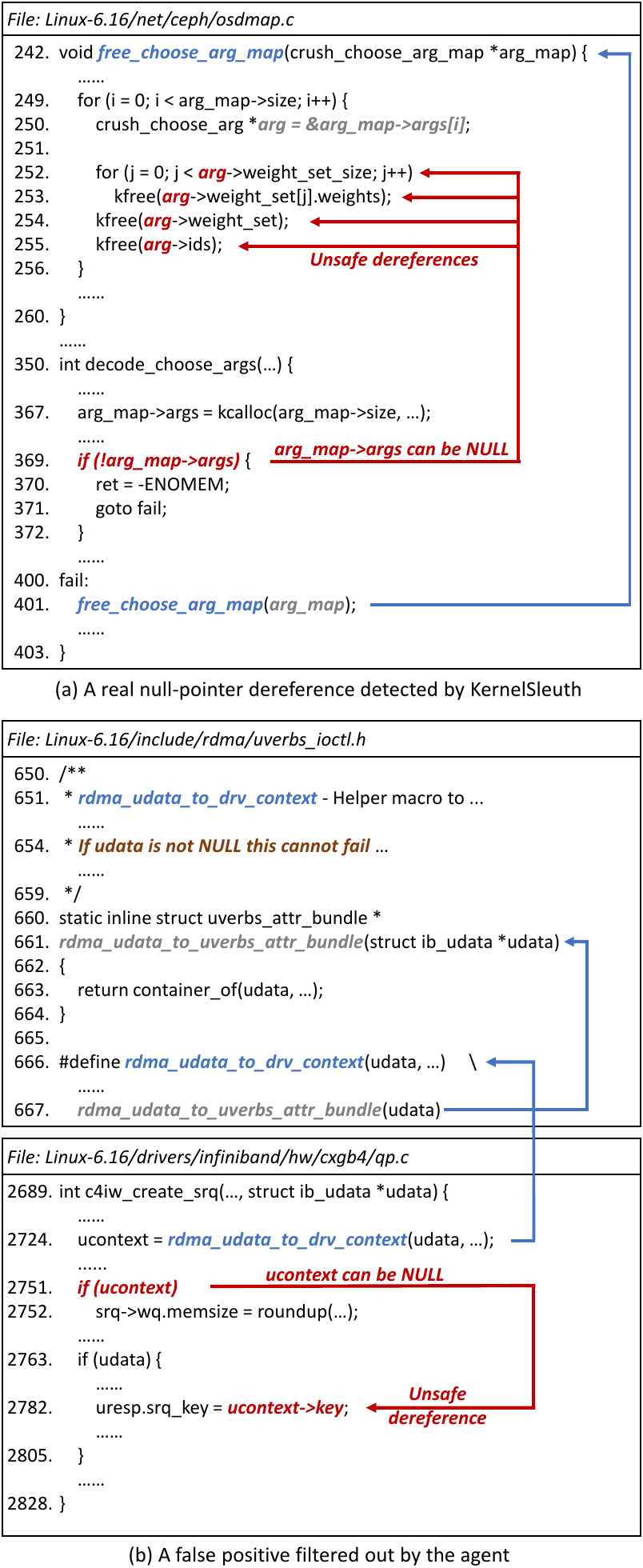}
	\caption{Case studies of bug detection.}
	\label{fig_evaluation_case_study}
\end{figure}

Figure~\ref{fig_evaluation_case_study} presents a real null-pointer dereference 
confirmed by the developers, as well as a false positive that is filtered out 
by our LLM-based agent.

\PP{A real null-pointer dereference.} At Line 367 in 
Figure~\ref{fig_evaluation_case_study}(a), the function {\tt 
decode\_choose\_args()} invokes {\tt kcalloc()} to allocate heap memory of size 
{\tt arg\_map->size} for {\tt arg\_map->args}. If the allocation fails, {\tt 
arg\_map->args} becomes NULL. The function then jumps to the {\tt fail} label 
and releases resources by calling {\tt free\_choose\_arg\_map()}.

In {\tt free\_choose\_arg\_map()}, the element addresses in the array {\tt 
arg\_map->args} are iteratively assigned to {\tt arg}. However, since {\tt 
arg\_map->args} is NULL, {\tt arg} also holds an invalid address. However, it 
is then dereferenced at several locations, leading to null-pointer dereferences.

This issue occurs only when the memory allocation fails, which is difficult to 
trigger during real execution or dynamic testing. As a result, the bug remained 
in the Linux kernel and escaped detection by existing works for about eight 
years (introduced in Linux~4.13 which was released in 2017) before being 
detected by \sys.

\PP{A false positive filtered out by the agent.} At Line 2751 in 
Figure~\ref{fig_evaluation_case_study}(b), {\tt ucontext} is checked by an {\tt 
if} statement, indicating that it may be NULL. However, it is then dereferenced 
via {\tt ucontext->key}, causing a suspicious null-pointer dereference.

To verify this issue, our agent first retrieves the knowledge of {\tt 
c4iw\_create\_srq()}. Then, it finds that {\tt ucontext} stems from {\tt 
rdma\_udata\_to\_drv\_context}, which in turn calls {\tt 
rdma\_udata\_to\_uverbs\_attr\_bundle()}. Thus the agent retrieves the 
knowledge of this callee function. Based on the knowledge, the agent concludes 
that {\tt ucontext} can be NULL only when {\tt udata} is NULL. Since {\tt 
udata} is checked for NULL before {\tt ucontext} is dereferenced, no 
null-pointer dereference exists in this case.

This example shows the importance of multi-dimensional kernel knowledge in 
false-positive filtering. By providing bug-relevant evidence beyond source 
code, such as comments and documentation, the kernel knowledge enables the 
agent to reason about implicit constraints and eliminate spurious reports 
effectively.

\subsection{Comparison Experiment}
\label{sbsec:comparison}

We aim to experimentally compare \sys with traditional static analysis tools 
and the LLM-based tools.

\PP {Traditional static tools.} We compare \sys with four traditional static 
tools widely used in Linux kernel development: Smatch~\cite{Smatch}, 
Coccinelle~\cite{Padioleau:Eurosys08}, Cppcheck~\cite{Cppcheck}, and Clang 
static analyzer (CSA)~\cite{CSA}. For Smatch, Cppcheck and CSA, we use them to 
detect all three types bugs including NPDs, UBIs and UAFs that detected by 
\sys. For Coccinelle, we just use its existing semantic patches to detect NPDs, 
as we do not find any existing semantic patch to detect UBIs or UAFs. 
Table~\ref{tbl_traditional_comparison_results} summarizes the comparison 
results. Cppcheck reports a large number of NPDs (714) and UBIs (3{,}153), 
while CSA reports a large number of NPDs (1{,}399), UBIs ({3{,}166}), and UAFs 
(547), making it impractical to manually inspect all reported issues due to the 
substantial human effort required. Therefore, we randomly sample 200 reports 
from each bug type of these tools for comparison.

\begin{table}[!t]
	\centering
	\caption{Comparison results of traditional static tools (real/all).}
	\label{tbl_traditional_comparison_results}
	\begin{tabular}{@{}lccccc@{}}
		\toprule
		& Smatch & Coccinelle & Cppcheck & CSA & \sys \\ \midrule
		NPD  &  0/40  &  2/12  &  3 in 200  &  10 in 200  &  74/101       \\
		UBI &  0/1   &  -   &   0 in 200   &  1 in 200  &  5/7        \\ 
		UAF &  13/18   &  -   &   7/9   &  5 in 200  &  1/1        \\ 
		Total &  13/59   &  2/12   &   10/409   &  16/600  &  80/109        
		\\ 
		\bottomrule
	\end{tabular}
\end{table}

(1) Two real NPDs reported by Coccinelle and two reported by CSA are also 
detected by \sys.

(2) One real NPD reported by Cppcheck is missed by \sys because \sys does not 
treat calls to memory-accessing APIs such as {\tt memcpy} and {\tt memset} as 
pointer dereference operations. This limitation can be addressed by extending 
\sys to recognize such APIs. The one real UBI reported by CSA is missed because 
\sys unrolls loops and recursive calls only once, which may cause some 
soundness loss.

(3) All remaining issues reported by the four tools but missed by \sys are 
noteworthy. They are associated with kernel test suites, such as {\tt KUnit}, 
and are intentionally introduced by developers for testing. Our agent filters 
out these reports because such test-only issues do not affect production kernel 
code and thus do not pose practical security risks.

(4) \sys identifies 76 real issues (including 70 NPDs, 5 UBIs and 1 UAF) missed 
by the four tools. Owing to the lack of inter-procedural or alias analysis, 
Cppcheck, Coccinelle, and Smatch fail to detect complex bugs involving multiple 
functions or alias relationships. Moreover, these tools do not reason about 
path feasibility, leading to numerous false positives. Although CSA considers 
alias relationships, it cannot handle the complex data structures widely used 
in kernel code and therefore misses many real issues. In addition, none of the 
four tools consider semantic information, such as the implicit constraints 
discussed in Section~\ref{subsec:static_analysis}, and consequently reports 
many false issues.

\PP{LLM-based tools.} We attempted to evaluate several related approaches for 
comparison. However, some lack publicly available implementations, while others 
could not be reproduced even with their provided Docker environments. 
LLIFT~\cite{Li:OOPSLA24} is the only approach we were able to reproduce. It 
uses an LLM to filter false-positive UBI reports generated by its static 
analyzer. However, since LLIFT's static analyzer is not publicly available, we 
use the UBI reports generated by \sys's static analyzer as input to evaluate 
and compare the false-positive filtering capabilities of the two approaches. 
Specifically, we convert the UBI reports into the input format required by 
LLIFT and run its provided Docker image following the instructions in its 
documentation. We then record the token consumption and analysis results. In 
addition, to compare \sys with a general-purpose agent, we provide Codex with 
each report generated by \sys's static analyzer along with the corresponding 
kernel source code, and record its analysis results. For a fair comparison, we 
use DeepSeek-V4.1-Flash as the LLM backend for both LLIFT and Codex. 
Table~\ref{tbl_llm_comparison_results} presents the comparison results of both 
LLIFT and Codex.

\begin{table}[!t]
	\centering
	\caption{Comparison results of LLM-based tools.}
	\label{tbl_llm_comparison_results}
	\setlength{\extrarowheight}{1.5pt}
	\begin{tabular}{cl|c|c|c}
		\hline
		&  Description   & LLIFT & Codex   & \sys    \\ \hline
		\multicolumn{1}{c|}{\multirow{4}{*}{NPD}}   & In (cache hit)  & -     & 
		1{,}139.7\,M & 1{,}038.8\,M \\ \cline{2-5} 
		\multicolumn{1}{c|}{}                       & In (cache miss) & -     & 
		180.0\,M  & 76.9\,M   \\ \cline{2-5} 
		\multicolumn{1}{c|}{}                       & Out             & -     & 
		48.9\,M   & 26.0\,M   \\ \cline{2-5} 
		\multicolumn{1}{c|}{}                       & real/all      & -     & 
		82/181  & 74/101  \\ \hline
		\multicolumn{1}{c|}{\multirow{4}{*}{UBI}}   & In (cache hit)  & 2.7\,M 
		& 
		21.5\,M   & 18.3\,M   \\ \cline{2-5} 
		\multicolumn{1}{c|}{}                       & In (cache miss) & 0.5\,M  
		& 
		3.4\,M    & 1.3\,M    \\ \cline{2-5} 
		\multicolumn{1}{c|}{}                       & Out             & 0.7\,M  
		& 
		0.9\,M    & 0.6\,M    \\ \cline{2-5} 
		\multicolumn{1}{c|}{}                       & real/all      & 3/12  & 
		5/13    & 5/7     \\ \hline
		\multicolumn{1}{c|}{\multirow{4}{*}{UAF}}   & In (cache hit)  & -     & 
		74.9\,M   & 27.5\,M   \\ \cline{2-5} 
		\multicolumn{1}{c|}{}                       & In (cache miss) & -     & 
		12.0\,M   & 2.2\,M    \\ \cline{2-5} 
		\multicolumn{1}{c|}{}                       & Out             & -     & 
		3.6\,M    & 0.6\,M    \\ \cline{2-5} 
		\multicolumn{1}{c|}{}                       & real/all      & -     & 
		2/6     & 1/1     \\ \hline
		\multicolumn{1}{c|}{\multirow{4}{*}{Total}} & In (cache hit)  & -     & 
		1{,}236.1\,M & 1{,}084.6\,M \\ \cline{2-5} 
		\multicolumn{1}{c|}{}                       & In (cache miss) & -     & 
		195.4\,M  & 80.4\,M   \\ \cline{2-5} 
		\multicolumn{1}{c|}{}                       & Out             & -     & 
		53.4\,M   & 27.2\,M   \\ \cline{2-5} 
		\multicolumn{1}{c|}{}                       & real/all      & -     & 
		89/200  & 80/109  \\ \hline
	\end{tabular}
\end{table}

(1) We convert the UBI reports into the input format required by LLIFT and run 
its provided Docker image following the instructions in its documentation. 
However, LLIFT can process only 64 candidate UBIs because the remaining 
candidates lack the ``initializer'' required by LLIFT. It consumes fewer input 
tokens than \sys, primarily because it terminates the analysis early for 
candidates without an initializer and therefore cannot process all candidate 
UBIs. LLIFT reports 13 UBIs in total, of which 3 are real. The 3 real UBIs are 
also detected by \sys. However, \sys detects 2 additional real UBIs while 
producing fewer false positives than LLIFT.

(2) Among the issues reported by Codex, 76 (including 70 NPDs, 5 UBIs, and 1 
UAF) are also detected by \sys. Of the remaining 13 issues (including 12 NPDs 
and 1 UAF) missed by \sys, one NPD involves a small memory allocation, while 
another involves memory allocation during the boot stage. \sys considers 
allocation failures highly unlikely under these two circumstances and therefore 
does not report them. The remaining 10 NPDs and 1 UAF are associated with 
kernel test suites and are filtered out by our agent because such test-only 
issues do not affect production kernel code and thus pose no practical security 
risks. In addition, \sys detects 4 real NPDs that are missed by Codex.

However, \sys reports substantially fewer false positives and consumes fewer 
tokens than Codex when verifying the candidate bugs, demonstrating its 
effectiveness.

\subsection{Effectiveness of Multi-Dimensional Kernel Knowledge}
\label{sbsec:evaluation_sensitive}

To evaluate the effectiveness of our multi-dimensional kernel knowledge, we 
construct a simplified variant of the \sys agent, which relies solely on 
text-based code search and source-code reading. We then use it to analyze all 
reports generated by the static analysis. Table~\ref{tbl_effectiveness_results} 
presents the detailed comparison results.

(1) All real issues reported by the variant are also detected by \sys, while 
\sys identifies 16 additional issues (including 15 NPDs and 1 UBI). Moreover, 
the variant reports more false positives than \sys, demonstrating the 
effectiveness of our multi-dimensional kernel knowledge in improving detection 
accuracy.

(2) The variant relies on text-based code searching and reading, invoking the 
corresponding tools 54.3\,K and 67.0\,K times, respectively. In contrast, \sys 
leverages multi-dimensional kernel knowledge, including symbol, usage, and API 
knowledge, as illustrated in Figure~\ref{fig_technique_overview}. The tools for 
retrieving these three types of knowledge are invoked 49.2\,K, 15.1\,K, and 
1.8\,K times, respectively. Overall, \sys requires substantially fewer tool 
invocations, demonstrating the efficiency of leveraging multi-dimensional 
kernel knowledge.

\begin{table}[!t]
	\centering
	\caption{Effectiveness Analysis of Multi-Dimensional Kernel Knowledge.}
	\label{tbl_effectiveness_results}
	\setlength{\extrarowheight}{1.5pt}
	\begin{tabular}{cl|c|c}
		\hline
		\multicolumn{2}{c|}{Description}                               & 
		Variant & \sys     \\ \hline
		\multicolumn{1}{c|}{\multirow{4}{*}{Bugs}}   & NPD (real/all)  & 
		59/99   & 74/101  \\ \cline{2-4} 
		\multicolumn{1}{c|}{}                        & UBI (real/all)  & 
		4/8     & 5/7     \\ \cline{2-4} 
		\multicolumn{1}{c|}{}                        & UAF (real/all)  & 
		1/1     & 1/1     \\ \cline{2-4} 
		\multicolumn{1}{c|}{}                        & Total (real/all) & 
		64/108  & 80/109  \\ \hline
		\multicolumn{1}{c|}{\multirow{3}{*}{Tokens}} & In (cache hit)  & 
		1648.7\,M & 1084.6\,M \\ \cline{2-4} 
		\multicolumn{1}{c|}{}                        & In (cache miss) & 
		104.0\,M    & 80.4\,M   \\ \cline{2-4} 
		\multicolumn{1}{c|}{}                        & Out             & 
		18.7\,M   & 27.2\,M   \\ \hline
		\multicolumn{1}{c|}{\multirow{6}{*}{Tools}}  & text\_search     & 
		54{,}305   & -       \\ \cline{2-4} 
		\multicolumn{1}{c|}{}                        & text\_read       & 
		66{,}692   & -       \\ \cline{2-4} 
		\multicolumn{1}{c|}{}                        & get\_sym\_know    & 
		-       & 49{,}223   \\ \cline{2-4} 
		\multicolumn{1}{c|}{}                        & get\_use\_know    & 
		-       & 15{,}133   \\ \cline{2-4} 
		\multicolumn{1}{c|}{}                        & get\_api\_know    & 
		-       & 1{,}822    \\ \cline{2-4} 
		\multicolumn{1}{c|}{}                        & Total           & 
		120{,}997  & 66{,}178   \\ \hline
	\end{tabular}
\end{table}

\subsection{Threats to Validity}

\PP{Threats to internal validity.} On the one hand, manually verifying kernel 
bugs is challenging due to the complexity of kernel code. To mitigate this 
threat, we evaluate our approach on an older kernel version (Linux~6.16), so 
that we can check subsequent releases to determine whether reported bugs have 
been fixed. This confirms 54 real bugs. We report or submit patches for the 
remaining 26 bugs, of which 22 have been confirmed by developers, while the 
other four are still pending. For one pending bug, we develop a PoC in QEMU 
that triggers a kernel crash through a user-space program, but the other three 
remain difficult to reproduce. On the other hand, since \sys relies on an 
LLM-based agent for bug verification, its results may be affected by the 
inherent randomness of LLMs. We set the temperature to 0.7 instead of the 
default value of 1.0 to reduce such randomness and improve the consistency of 
the analysis.

\PP{Threats to external validity.} Our evaluation is conducted on Linux~6.16 
with the x86-64 architecture. Although we use the {\tt allyesconfig} 
configuration to enable as many kernel components as possible, the 
effectiveness of \sys may still vary across different kernel versions, 
architectures, and configurations. Moreover, although our approach is designed 
for kernel bug detection, applying it to other operating systems may require 
adapting the kernel-specific knowledge base to their respective codebases and 
APIs. Evaluating \sys across a broader range of kernel versions, architectures, 
configurations, and operating systems is left for future work.

\section{Discussion}
\label{sec:discussion}
\PP{Configurable framework.} \sys is a configurable framework that can be 
flexibly customized to detect various types of bugs. With \sys, users can focus 
on designing finite-state machines to detect different bugs, while abstracting 
away complex underlying analyses such as alias analysis. In addition, with the 
multi-dimensional kernel knowledge, \sys can automatically perform bug 
verification using different LLM APIs, regardless of the bug type. This can 
significantly improve the detection precision. Users can directly feed bug 
reports from different program analysis tools such as Smatch, Coccinelle, 
Cppcheck and CSA into the LLM-based agent of \sys, which can automatically 
analyze these reports and filter out most false positives.

\PP{Limitations and future work.} \sys has several limitations. First, it does 
not perform bottom-up analysis and may miss some bugs. In future work, we plan 
to explore bottom-up analysis and enhance our alias-aware typestate analysis to 
detect more potential null-pointer dereferences. Second, we do not 
systematically study the prompts used by \sys, which can still lead to some 
false positives. In future work, we plan to explore more effective prompts to 
further improve the precision of \sys.

\PP{Artifact Availability.} Users can refer to 
\url{https://github.com/TuoLi96/HanGuangAnalyzer} for instructions on using 
\sys. They can define finite-state machines in JSON format and use \sys to 
detect various types of bugs.
\section{Related Work}
\label{sec:related}

\PP{Traditional static bug detection.} Although static bug detection has been 
studied for decades since its early introduction~\cite{Cousot:POPL77, Johnson}, 
it continues to show strong potential. Many works~\cite{Dossche:arXiv24, 
Liang:arXiv25, Zhai:FSE20, Suzuki:ISSREW20, Suzuki:ATC24, Xing:Security24, 
Zhan:TSE22, Machiry:Security17, Zhang:Security19} apply static analysis 
techniques to detect various bugs in the Linux kernel. For example, Zhai et 
al.~\cite{Zhai:FSE20} proposed a practical tool, UBITect, to detect 
use-before-initialization issues in the Linux kernel. However, UBITect relies 
on source-sink analysis and traverses control-flow paths between source and 
sink locations, which can be time-consuming. Suzuki et 
al.~\cite{Suzuki:ISSREW20} proposed a method to detect memory leaks in kernel 
code by analyzing error-handling paths, but it only performs field-based alias 
analysis and thus suffers from limited precision. To better balance analysis 
cost and detection capability, Suzuki et al.~\cite{Suzuki:ATC24} later designed 
FiTx, which can efficiently detect bugs in kernel code and be embedded into the 
daily development workflow. Despite its lightweight design, FiTx achieves 
promising results and outperforms several practical tools such as CSA and 
Cppcheck. Beyond bug detection, some works also focuses on automated bug 
fixing. For instance, Xing et al.~\cite{Xing:Security24} proposed CONCH, which 
can repair null-pointer dereferences based on an context graph. However, 
traditional static bug detection techniques do not consider semantic 
information and report many false positives due to implicit constraints, as 
discussed in Section~\ref{subsec:static_analysis}.

\PP{LLM-based bug detection.} Recently, large language models (LLMs) have 
demonstrated promising performance in code analysis, particularly in reasoning 
about semantic information in programs. Prior studies~\cite{Du:ICSE26} show 
that LLMs can significantly reduce false positives in static bug detection. As 
a result, many recent works~\cite{Guo:arXiv25,Shemetova:EASE25, Li:ASE25, 
Li:OOPSLA24, Du:arXiv25, Yang:SOSP25} incorporate LLMs to enhance static 
analysis. For example, Shemetova et al.~\cite{Shemetova:EASE25} proposed LAMeD, 
which automatically generates annotations for static analysis tools to detect 
memory leaks. Li et al.~\cite{Li:ASE25} integrated LLMs into the taint-analysis 
workflow of the Linux kernel, substantially improving the precision of 
taint-style bug detection. Then, Li et al.~\cite{Li:OOPSLA24} further 
integrated LLMs into static analysis to detect use-before-initialization bugs 
in the Linux kernel by enhancing path analysis, achieving both high precision 
and efficiency. Similarly, Du et al.~\cite{Du:arXiv25} proposed an iterative 
path-feasibility analysis framework that employs LLMs to optimize 
path-sensitive analysis. Their evaluation shows that it can significantly 
reduce false positives. From a different perspective, Yang et 
al.~\cite{Yang:SOSP25} leveraged LLMs to automatically develop static analysis 
tools for detecting bugs in the Linux kernel, also achieving promising results.

In contrast to prior work, \sys constructs a multi-dimensional kernel knowledge 
that enables precise retrieval of bug-relevant evidence while avoiding large 
amounts of irrelevant context. Based on this knowledge, \sys combines 
alias-aware typestate analysis for candidate reduction with LLM-based 
verification for false-positive elimination. By reducing both the number of 
reports requiring verification and the amount of evidence analyzed for each 
report, \sys enables cost-effective bug detection.
\section{Conclusion}
\label{sec:conclusion}

In this paper, we presented \sys, a typestate-guided agent that combines 
multi-dimensional kernel knowledge, alias-aware typestate analysis, and 
LLM-based verification for cost-effective Linux kernel bug detection. By 
retrieving bug-relevant evidence and reducing the verification space, \sys 
makes LLM-assisted bug detection practical at kernel scale. Our evaluation on 
Linux~6.16 identifies 80 real bugs with a false-positive rate of 26.6\%. Among 
these, 26 are previously unknown, and 22 have been confirmed by the 
corresponding developers following our bug reports or patch submissions. 
Furthermore, 8 bugs have been assigned CVE identifiers, highlighting their 
security impact. The analysis of the entire Linux kernel incurs only 
approximately \$32 in API costs. These results demonstrate the practicality and 
cost-effectiveness of LLM-assisted kernel bug detection.

\bibliographystyle{IEEEtran}
\bibliography{ref}

\vspace{-15pt}

\begin{IEEEbiography}[{\includegraphics[width=1in,height=1.25in,clip,keepaspectratio]{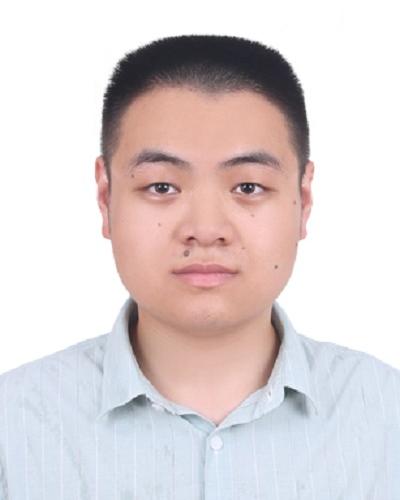}}]{Tuo
 Li} received the Ph.D. degree from Tsinghua University in 2025. He is 
 currently a postdoctoral researcher with the Department of Computer Science 
 and Technology, Tsinghua University, working with Prof. Shi-Min Hu. He has 
 published papers in leading journals and conferences, including ACM 
 Transactions on Computer Systems (TOCS), ASPLOS, and USENIX Security. His 
 research interests include program analysis, system software reliability, and 
 LLM-based bug detection agents. He serves as a reviewer for ACM Transactions 
 on Software Engineering and Methodology (TOSEM).

\end{IEEEbiography}

\vspace{-15pt}

\begin{IEEEbiography}[{\includegraphics[width=1in,height=1.25in,clip,keepaspectratio]{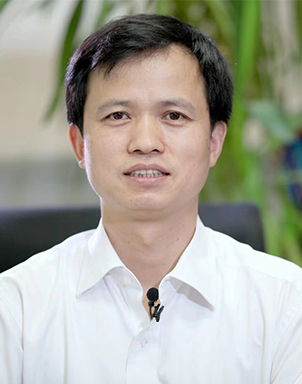}}]{Shi-Min
 Hu}
(Fellow, IEEE) received the Ph.D. degree from Zhejiang University in 1996. He 
is currently a professor with the Department of Computer Science and 
Technology, Tsinghua University, Beijing, China. He has authored more than 100 
papers published in leading journals and refereed conferences. His research 
interests include digital geometry processing, video processing, rendering, 
computer animation, computer-aided geometric design and system software 
reliability. Dr. Hu is the editor-in-chief of Computational Visual Media and on 
the editorial boards of several prestigious journals, including {\it Computer 
Aided Design} and {\it Fundamental Research}. He is a senior member of 
Association for Computing Machinery and fellow of China Computer Federation and 
Solid Modeling Association.
\end{IEEEbiography}

\vfill

\end{document}